\pdfoutput=1
\documentclass[12pt]{iopart}

\usepackage{iopams}  
\expandafter\let\csname equation*\endcsname=\relax
\expandafter\let\csname endequation*\endcsname=\relax

\usepackage{physics}                            
\usepackage{bm}									
\usepackage{enumerate}							
\usepackage{amssymb}							
\usepackage[dvipsnames]{xcolor}					
\usepackage[colorlinks=true,allcolors=RoyalBlue]{hyperref}
\hypersetup{colorlinks=true}
\usepackage[capitalize]{cleveref}               
\usepackage{graphicx,color}
\usepackage{xcolor}
\usepackage{bbold}                              
\usepackage{cite}
\usepackage{tikz}
\usepackage[utf8]{inputenc}
\usepackage{braket}
\usepackage[normalem]{ulem} 
\usepackage{comment}

\newcommand{\n}{\nonumber}

\makeatletter
\renewcommand{\thefootnote}{\arabic{footnote}}
\def\@fnsymbol#1{\arabic{#1}}
\renewcommand\@makefnmark{\hbox{\textsuperscript{\thefootnote}}}
\long\def\@makefntext#1{\noindent\hbox{\textsuperscript{\thefootnote}}#1} 
\makeatother
\usepackage{etoolbox}
\makeatletter
\newrobustcmd{\fixappendix}{%
  \patchcmd{\l@section}{1.5em}{7em}{}{}%
  \patchcmd{\l@subsection}{2.3em}{7em}{}{}%
}
\makeatother

\newcommand{\thetitle}{Quasi-long-range order in a solvable two-species annihilation process with steady particle inflow}

\begin{document}
\title[\thetitle]{\thetitle}
\author{Davide Venturelli$^{1}$, Alessio Squarcini$^{2,3}$, Gleb Oshanin$^{1}$, and Luca Peliti$^{4}$}
\address{$^1$ Sorbonne Université, Laboratoire de Physique Théorique de la Matière Condensée, CNRS-UMR 7600, 4 Place Jussieu, 75252 Paris Cedex 05, France}
\address{$^2$ Complex Systems and Statistical Mechanics, Department of Physics and Materials Science, University of Luxembourg, 30 Avenue des Hauts-Fourneaux, L-4362 Esch-sur-Alzette, Luxembourg}
\address{$^3$ Faculty of Physics, University of Vienna, Boltzmanngasse 5, 1090 Vienna, Austria}
\address{$^4$ Santa Marinella Research Institute, Santa Marinella, Italy}

\begin{abstract}
We consider a simple reaction--diffusion system which provides an exactly solvable example of the emergence of scale-free spatial order in a nonequilibrium steady state. 
Particles of two species, $A$ and $B$, are independently injected at equal rates onto the sites of a hypercubic lattice, and perform independent continuous-time random walks with the same diffusion coefficient. 
Particles of opposite species annihilate 
upon encounter, $A+B\longrightarrow \varnothing $, and do not interact otherwise.
Using the Gardiner--Chaturvedi representation,
we show that the system relaxes toward a nonequilibrium stationary state with power-law decaying particle-particle correlations, i.e.,~a quasi-long-range order emerges. We show that the approach to the steady state takes place as a power law in time.
\end{abstract}

\vspace{10pt}
\begin{indented}
\item[]\today
\end{indented}

\tableofcontents

\markboth{}{\thetitle}

\setcounter{footnote}{0} 

\section{Introduction}

Fifty years have passed since Doi introduced the second-quantization formalism of quantum many-body theory into classical statistical physics~\cite{Doi1976a,Doi1976b}\footnote{This article is a contribution to the Special Issue \textit{\href{https://iopscience.iop.org/collections/jpa-260710-1179}{Focus on Doi--Peliti Field Theories and Applications}}, celebrating this anniversary.}. One of the attractive features of 
what is now known as the
Doi--Peliti formalism is that it turns elementary stochastic reaction rules into field theories in which collective behavior, conservation laws, and fluctuation effects become explicit. Doi's second-quantized representation maps the occupation-number master equation onto an operator problem in Fock space~\cite{Doi1976a,Doi1976b}, while Peliti's coherent-state construction converts it into a field theory~\cite{Peliti1985}. These methods have become standard tools for stochastic reaction--diffusion systems, particularly in situations where fluctuations invalidate conventional rate equations, and perturbative or renormalization-group methods are required~\cite{TauberHowardVollmayrLee2005}. Since such systems are only rarely exactly solvable, it is especially useful to identify simple microscopic models for which these techniques lead to explicit exact results, while at the same time revealing collective behavior that is far from obvious from the underlying reaction scheme.

The present paper provides such an example, which we address using the closely related Poisson representation of Gardiner and Chaturvedi~\cite{GardinerChaturvedi1977,ChaturvediGardiner1978,
	ChaturvediGardinerWalls1976,Oshanin2004}. We consider perhaps the simplest two-species irreversible reaction,
\[
A+B\longrightarrow\varnothing ,
\]
where $A$ and $B$ particles diffuse with the same diffusion coefficient, and are independently and homogeneously injected at equal rates. The reaction is local, the sources are spatially uncorrelated, there are no long-ranged interactions or externally imposed spatial structures, and no parameter is tuned to a critical point. Viewed merely as a kinetic scheme, the model could hardly appear more conventional. Nevertheless, we show that it possesses a highly nontrivial nonequilibrium stationary state whose long-distance properties can be obtained exactly.

The $A+B$ reaction in the presence of external particle input has a substantial history. Earlier studies concentrated predominantly on low-dimensional systems, where fluctuations are particularly strong \cite{OvchinnikovBurlatskii1986,AnackerKopelman1987,LindenbergWestKopelman1988}. In $d=1$ and $d=2$, annihilation amplifies local fluctuations in the relative populations of the two species, leading to segregation into increasingly large $A$-rich and $B$-rich regions. Such pronounced segregation is absent in three dimensions, which might suggest that the stationary state in $d>2$ becomes essentially homogeneous beyond some finite correlation length.

The three-dimensional problem with external input was also addressed previously~\cite{ArgyrakisBurlatskyClementOshanin2001}. 
That analysis, however, was based on continuous-space reaction--diffusion equations postulated at a macroscopic level rather than derived directly from the microscopic master equation. Moreover, the resulting hierarchy of correlation functions was closed by a truncation at the level of third-order correlations. Since this closure is not controlled, it does not establish the long-distance stationary correlations exactly. 

Our aim here is to revisit the problem without either of these approximations. We start from the exact occupation-number master equation and use the Poisson representation of Gardiner and Chaturvedi~\cite{GardinerChaturvedi1977,ChaturvediGardiner1978,ChaturvediGardinerWalls1976} to transform it exactly into a set of stochastic reaction--diffusion equations. The resulting Langevin problem can then be analyzed following the strategy introduced by Rey and Cardy~\cite{ReyCardy1999}. In this way, the long-distance and long-time results derived below follow directly from the microscopic stochastic dynamics and require no truncation of the correlation hierarchy.

The outcome is rather unexpected. Although the macroscopic segregation characteristic of low dimensions does not occur for $d>2$, the stationary state is by no means spatially featureless: instead, it retains scale-free correlations extending to arbitrarily large particle--particle separations $\rho$. We find exactly that the asymptotic correlations decay as 
$1/\rho^{d-2}$
and are therefore Coulomb-like, proportional to $1/\rho$, in three dimensions. The approach to this stationary state is likewise anomalously slow: the correlations approach their stationary values algebraically, with the asymptotic correction decaying as $t^{-(d-2)/2}$. 

Both results originate from a particularly simple structural property of the reaction: since every annihilation event removes exactly one $A$ and one $B$, it cannot directly change the difference between their local populations. The corresponding difference field therefore constitutes a massless diffusive mode: diffusion redistributes it and the independent sources continuously excite its fluctuations, while the reaction itself provides no restoring term. As we argue below, it is this mode that generates both the scale-free stationary correlations and the algebraically slow relaxation.

There is a close analogy here with the work of Rey and Cardy on reversible reactions such as $A+A\rightleftharpoons C$ and $A+B\rightleftharpoons C$~\cite{ReyCardy1999}, where conserved diffusive modes produce an algebraic approach to equilibrium (see also~\cite{ZeldovichOvchinnikov1977,ZeldovichOvchinnikov1978,OshaninBurlatsky1989,GopichSzabo2002,Voituriez-2005} and references therein). Yet, the irreversible annihilation problem considered here is conceptually different in an important aspect: the independent sources maintain the system permanently out of equilibrium, and the asymptotic stationary state itself possesses nontrivial long-range correlations. Nevertheless, the underlying mathematical mechanism is sufficiently similar that the Rey--Cardy construction provides a natural route to the exact treatment developed below.

Our use of the Gardiner--Chaturvedi Poisson representation rather than the Doi--Peliti representation deserves a comment, given the close relation between the two. In the Poisson representation (whose main steps are recalled in \ref{app:GC-method}), the occupation-number probability distribution is expanded in Poisson kernels: these are precisely the coherent states on which Peliti's path integral is built. For the reaction scheme considered here, this transforms the master equation exactly into a Fokker--Planck equation and, equivalently, into Langevin equations for auxiliary Poisson fields. Although these fields are not ordinary fluctuating concentrations, their averages and products generate the physical factorial moments. The Doi--Peliti and Poisson representations are thus closely related formulations of the same microscopic stochastic dynamics, and can lead to essentially the same auxiliary Langevin description~\cite{Droz1994,GopichSzabo2002}. The present problem therefore provides a useful illustration of their complementarity: the Doi--Peliti construction emphasizes the underlying operator and field-theoretic structure, whereas the Poisson representation provides, in this case, an especially direct route from the exact master equation to an exactly tractable stochastic field theory.

The rest of the presentation is organized as follows. After introducing the model and the corresponding master equation in \cref{sec:model}, in \cref{sec:GC} we delineate how to approach it using the Gardiner--Chaturvedi method. In \cref{sec:correlations-analysis} we then analyze the particle--particle correlation functions, and derive their exact scale-free spatial decay and temporal approach to the nonequilibrium stationary state. In \cref{sec:density}, we provide an approximate scheme to describe the dynamics of the single-species average density, and to get a physical picture of the stationary state. Finally, in \cref{sec:conclusions} we summarize our results and comment on future perspectives.

\section{The model}
\label{sec:model}

Consider a $d$-dimensional regular hypercubic lattice with sites $x =(x_1,x_2, \ldots, x_d)=\{x_j\}$ and lattice spacing $l$,
 populated by two types of particles, $A$ and $B$. 
The $A$ and $B$ particles perform unconstrained, identical random 
walks between nearest-neighbor sites, and an arbitrary number of particles can occupy any lattice site simultaneously. 
Yet, particles appearing at the same site may react, $A + B \to \varnothing$, at a rate $K$, 
and the product $\varnothing$ 
immediately  
leaves the system. 
Finally, particles $A$ and $B$ are continuously 
 generated by a steady source, independently of 
 each other, of the previous history, of the occupations of the sites, and with the same mean 
 rates $J_A = J_B\equiv J$.

 The state of the system at time $t$ is determined by the time-dependent numbers
  $A(x)$ and $B(x)$ of $A$ and $B$ particles at site $x$ of the lattice. 
 Note that, by symmetry, evidently all moments $\left<\left<A^n(x)\right>\right> = \left<\left<B^n(x)\right>\right>$, where the double angle 
 brackets here and henceforth denote averaging with respect to different realizations of the process. 
 Next, the sets of such numbers are denoted as $\{A\}$ and $\{B\}$, and $P_t(A,B)$ denotes the probability of finding the system at 
 time $t$ in the $\{A\}$ and $\{B\}$ state.

The starting point of our analysis is the following continuous-time master equation describing the time evolution of $P_t(A,B)$:
\begin{equation}
\label{master}
\partial_t P_t(A,B) = \underline{\cal D} P_t(A,B) + \underline{\cal R} P_t(A,B) + \underline{\cal G} P_t(A,B) ,
\end{equation}
where $\partial_t $ denotes the time derivative, while 
$\underline{\cal D}$, $\underline{\cal R}$, and $\underline{\cal G}$ 
are the operators describing the contributions 
to $\partial_t P_t(A,B)$ due to diffusion, reaction, and generation of particles, 
respectively --- which we now specify. 
First, the contribution due to nearest-neighbor random walks of $A$ and $B$ particles on the lattice
can be written as
\begin{align}
&\underline{\cal D} P_t(A,B) = \frac{D}{l^2} \sum_{x} \sum_{e_x} \left[(A(x+e_x) +1) P_t(A(x)-1, A(x+e_x)+1,B) - A(x) P_t(A,B)\right] \n \\
&\quad + \frac{D}{l^2} \sum_{x} \sum_{e_x} \left[(B(x+e_x) +1) P_t(A,B(x)-1, B(x+e_x)+1) - B(x) P_t(A,B)\right] ,
\label{diffusion}
\end{align}
where $D$ is the diffusion coefficient of $A$ and $B$ particles, namely $D = l^2/\tau$ with $\tau$ being the characteristic hopping time, while the symbol
$\sum_{e_x}$ denotes the sum over all possible orientations of the unit lattice vector $e_x$ of the site $x$. 
Second, the contribution due to the irreversible reaction between $A$ and $B$ particles appearing simultaneously on the same site reads
\begin{align}
\label{reaction}
\underline{\cal R} P_t(A,B) &= K \sum_x \left[(A(x)+1) (B(x)+1) P_t(A(x)+1,B(x)+1) - A(x) B(x) P_t(A,B) \right] ,
\end{align}
and finally, the contribution due to independent generation of $A$'s and $B$'s
is given by
\begin{align}
\label{generation}
\underline{\cal G} P_t(A,B) &= J \sum_x \left[P_t(A(x)-1,B) +P_t(A,B(x)-1)-2 P_t(A,B) \right] .
\end{align}

\section{Approach via the Gardiner--Chaturvedi method}
\label{sec:GC}

The master equation~\eqref{master} is unsolvable as it stands, so here we approach it using the Gardiner--Chaturvedi method, whose steps are briefly recalled in \ref{app:GC-method}.
To this end, we first project the particles numbers $A(x)$ and $B(x)$ onto the complex Poisson fields $\alpha_x$ and $\beta_x$ via the transformation:
\begin{equation}
\label{poisson}
P_t(A,B) = \int \prod_x d\alpha_x d\beta_x \frac{\exp(-\alpha_x) \alpha^{A(x)}_x}{A(x)!} \, \frac{\exp(-\beta_x) \beta^{B(x)}_x}{B(x)!} \, F_t(\alpha,\beta) ,
\end{equation}
where the integration contour is chosen in such a way that $F_t(\alpha,\beta)$ vanishes on the boundary. The existence of this transformation (and of its inverse) is well documented~\cite{GardinerChaturvedi1977}; 
in particular, it is straightforward to realize that the factorial moments of arbitrary order of, say, $A(x)$,  
are equal to the moments of the Poisson fields $\alpha_x$:
\begin{equation}
\left<\left<A(x) \left(A(x)-1\right) \left(A(x) - 2\right) \ldots \left(A(x) - (n-1)\right)\right>\right> = \left\langle\!\!\left\langle \frac{A(x)!}{(A(x) - n)!}  \right\rangle\!\!\right\rangle = \left\langle \alpha^n_x\right\rangle ,
\label{eq:factorial-moments}
\end{equation}
where the single-angle brackets denote averaging with respect to $F_t(\alpha,\beta)$. 
Analogous relations can be straightforwardly obtained for the pairwise correlation functions:
\begin{equation}
\label{corr1}
\langle \langle A(x) B(x')\rangle\rangle = \langle \alpha_x(t) \beta_{x'}(t)\rangle ,
\end{equation}
\begin{equation}
\label{corr2}
\langle\langle A(x) A(x')\rangle\rangle = \langle \alpha_x(t) \alpha_{x'}(t)\rangle + \delta_{x,x'} \langle \alpha_x(t)\rangle ,
\end{equation}
and
\begin{equation}
\label{corr3}
\langle \langle B(x) B(x')\rangle\rangle = \langle \beta_x(t) \beta_{x'}(t)\rangle + \delta_{x,x'} \langle \beta_x(t)\rangle .
\end{equation}

Following standard calculations reported in \ref{app:PDE-F}, we find the following equation governing the time evolution of $F_t(\alpha,\beta)$ :
\begin{align}
    \partial_t F_t(\alpha,\beta) &= - \frac{D}{l^2} \sum_x \left(\frac{\partial }{\partial \alpha_x} \triangle_x \alpha_x + \frac{\partial }{\partial \beta_x} \triangle_x \beta_x\right) 
 F_t(\alpha,\beta) \nonumber\\
 &\quad + K \sum_x  \left(\frac{\partial}{\partial \alpha_x} + \frac{\partial}{\partial \beta_x} - \frac{\partial^2}{\partial \alpha_x \partial \beta_x}\right) \alpha_x \beta_x F_t(\alpha,\beta) 
 \nonumber\\&\quad 
- J \sum_{x} \left(\frac{\partial}{\partial \alpha_x} + \frac{\partial}{\partial \beta_x}\right) F_t(\alpha,\beta) ,
\label{eq:PDE-F}
\end{align}
where $\triangle_x \alpha_x = \sum_{e_x} \alpha_{x + e_x} - 2 d \alpha_x$ is the lattice Laplacian.
This is a partial differential equation of the Fokker--Planck type, which is completely equivalent to the initial master equation~\eqref{master}. We observe that 
$F_t(\alpha,\beta)$, however, need not be positive, so it is best viewed as a Markovian quasi-probability. Note also that  
the first derivative terms describe diffusion, random input and reaction, and correspond to the streaming term of the ordinary Fokker--Planck equation --- while the second derivative terms involve only reaction. As a matter of fact, 
it is precisely the most decisive 
strength of the Poisson transformation as an exact analytic tool
that the spatial diffusion appears only in the drift term of the Fokker--Planck-type equation.

Our next step consists in writing the underlying Langevin equations obeyed by the Poisson fields $\alpha_x$ and $\beta_x$. Using the It\=o prescription for the noise, we obtain
\begin{equation}
    \label{alpha}
    \partial_t \alpha_x(t) = \frac{D}{l^2}  \triangle_x \alpha_x(t) - K \alpha_x(t) \beta_x(t) + J + \xi_{\alpha}(x,t) ,
\end{equation}
and
\begin{equation}
    \label{beta}
    \partial_t \beta_x(t) = \frac{D}{l^2}  \triangle_x \beta_x(t) - K \alpha_x(t) \beta_x(t) + J + \xi_{\beta}(x,t) ,
\end{equation}
where 
$ \xi_{\alpha}(x,t) $ and $ \xi_{\beta }(x,t) $ are two complex Gaussian noises with zero mean, and whose correlations are given by
$
\langle  \xi_{\alpha}(x,t) \xi_{\alpha}(x',t') \rangle = \langle  \xi_{\beta}(x,t) \xi_{\beta}(x',t') \rangle = 0,
$
and
\begin{align}
\langle  \xi_{\alpha}(x,t) \xi_{\beta}(x',t') \rangle &= - K \langle  \alpha_x(t) \beta_{x'}(t') \rangle  \delta_{x,x'} \delta(t - t') 
\nonumber\\&
= - \left( J - \partial_t \langle  \alpha_x(t) \rangle\right)  \delta_{x,x'} \delta(t - t').
\label{eq:averages-xi}
\end{align}
In the second step we have averaged over Eq.~\eqref{alpha} and
noted that $\langle  \alpha_x(t) \rangle$ is evidently homogeneous in space (provided that so was the initial condition), so that $\langle  \alpha_x(t) \rangle = \alpha_t$, where $\alpha_t$ is a function of time only. 
Hence, in the following we will simply denote $\partial_t \langle  \alpha_x(t) \rangle$ as $\dot{\alpha}_t$.
Averaging over Eqs.~\eqref{alpha} and \eqref{beta} gives
\begin{equation}
\label{a}
\dot{\alpha}_t = \dot{\beta}_t = - K \langle \alpha_x(t) \beta_x(t)\rangle + J,
\end{equation}
which thus couples the evolution of the observable mean density $\left\langle \left\langle A(x)\right\rangle\right\rangle = \left\langle\left\langle  B(x)\right\rangle\right\rangle = \alpha_t$ (see Eq.~\eqref{eq:factorial-moments}) to the evolution of the pairwise correlations of the Poisson fields.

We stress that the Langevin equations~\eqref{alpha} and~\eqref{beta} could equivalently have been obtained within the Doi--Peliti formalism, upon representing the quartic vertices of the corresponding dynamical action via auxiliary variables using the Hubbard--Stratonovich transformation, and then integrating out the respective conjugate Doi--Peliti 
fields~\cite{Droz1994,ReyCardy1999}. 
When solely interested in the computation of correlation functions (and not, for instance, in the identification of symmetries and in renormalization group calculations),
the Gardiner--Chaturvedi method can thus provide a shortcut from the master equation~\eqref{master} to the corresponding auxiliary Langevin equations\footnote{This shortcut is, however, specific to reactions involving at most two reactant particles and at most two product particles (see \ref{app:GC-method}). Otherwise, the equation for the quasi-probability $F_t$ contains derivatives of order higher than two, and is thus no longer of the Fokker--Planck type: correspondingly, the Doi--Peliti action contains vertices with more than two response fields, which cannot be decoupled through a Hubbard--Stratonovich transformation into a Langevin equation with Gaussian noise. In this case, exact Langevin equations can still be derived for some classes of reactions (e.g.~single-species branching $A\to pA$ with arbitrary $p$, combined with pairwise annihilation or coagulation, for a stochastic variable related to the response field~\cite{Benitez2016}); more generally, correlation functions might still be accessible perturbatively within the Doi--Peliti formalism, e.g.~by means of a renormalized diagrammatic expansion.}.

The analysis of Eqs.~\eqref{alpha} and~\eqref{beta}, and in particular of the ensuing particle--particle correlation functions, will be the focus of the next Section; to this end, it will prove useful to introduce
local deviations of the Poisson fields from their average values as
\begin{equation}
\label{locals}
\delta \alpha_x(t) = \alpha_x(t) - \alpha_t , \qquad \delta \beta_x(t) = \beta_x(t) - \alpha_t ,
\end{equation}
where of course $\langle \delta \alpha_x(t) \rangle = \langle \delta \beta_x(t) \rangle = 0 $.

\section{Analysis of the particle--particle correlations}
\label{sec:correlations-analysis}

In this Section, we study the particle--particle correlation functions following an approach similar to the one adopted by Rey and Cardy in Ref.~\cite{ReyCardy1999}, 
where they considered reversible diffusion-controlled reactions of the type
\begin{equation}
A+A\rightleftharpoons C,\qquad A+B\rightleftharpoons C,
\end{equation}
and studied the asymptotic approach to equilibrium.  Their key observation was that the reaction does not relax all linear combinations of the densities: instead, one or more conserved combinations evolve only by diffusion.  In the stochastic formulation these conserved combinations are therefore \textit{massless} diffusive fields, whereas the combinations directly affected by the reaction possess a finite local relaxation rate.  Rey and Cardy first derived exact stochastic equations, then separated the slow conserved fields from the fast reaction-controlled fields, and finally expanded the latter in powers of the former.  The ensuing long-time algebraic corrections are generated by the diffusion of the conserved fluctuations.

The present problem is irreversible and driven, rather than reversible and relaxing to thermodynamic equilibrium\footnote{In particular, contrary to the case of reversible reactions~\cite{ReyCardy1999}, here 
the amplitude of correlations in Eq.~\eqref{eq:averages-xi} does not vanish as $t \to \infty$, which actually signifies that the state reached by the system as $t \to \infty$ is not the true thermodynamic equilibrium, but rather a non-equilibrium steady-state.}, but the same structural idea still applies. To see this, note first that every annihilation event removes one particle $A$ and one $B$; the reaction therefore cancels identically from the difference field (see Eq.~\eqref{locals})
\begin{equation}
    \label{eq:def-eta}
    \eta_x(t)\equiv \delta\alpha_x(t)-\delta\beta_x(t),
\end{equation}
while it remains in the sum field
\begin{equation}
    \label{eq:def-sigma}
    \sigma_x(t)\equiv \delta\alpha_x(t)+\delta\beta_x(t).
\end{equation}
Indeed, using the Langevin equations~\eqref{alpha} and~\eqref{beta},
one can derive
\begin{equation}
\label{eta}
\partial_t \eta_x(t) = D  \triangle \eta_x(t)  + f(x,t) ,
\end{equation}
where we called for brevity $\triangle=l^{-2}\triangle_x$. Here, the resulting noise term
\begin{equation}
f(x,t) = \xi_{\alpha}(x,t) - \xi_{\beta}(x,t) 
\end{equation}
has zero mean and correlations
\begin{equation}
    \langle f(x,t) f(x',t')\rangle = 2 \left( J - \partial_t \alpha_t \right)  \delta_{x,x'} \delta(t - t') ,
    \label{eq:f-corr}
\end{equation}
which are now positive, as compared to those of the Poisson fields $\alpha_x(t)$ and $\beta_x(t)$ in Eq.~\eqref{eq:averages-xi}.
Similarly, adding the two exact Langevin equations~\eqref{alpha}--\eqref{beta} and subtracting their spatially homogeneous average~\eqref{a} gives, upon noticing that $\left\langle \sigma_x\right\rangle=0$,
\begin{align}
\partial_t\sigma_x
=D\triangle\sigma_x-2K\alpha_t\sigma_x 
+\frac K2\left[
\langle\sigma_x^2\rangle - \sigma_x^2
+\eta_x^2-\langle\eta_x^2\rangle
\right]+\xi_{\alpha,x}+\xi_{\beta,x}.
\label{eq:sigma-exact}
\end{align}
It is then already evident that the difference field $\eta_x(t)$ is massless, and it
thus represents the slow, reaction-neutral field; by contrast, the sum $\sigma_x(t)$ is the fast reaction-controlled field. The purpose of the following derivation is to show explicitly how the correlations of $\eta$ actually determine the large-distance particle correlations.

\subsection{Long-range particle--particle correlations in the stationary state}
\label{sec:correlations}

For two distinct sites $x\neq x'$, we introduce the connected, equal-time particle--particle correlation functions
\begin{align}
    G_{AA}(x-x',t)&=
    \langle \langle A(x,t)A(x',t)\rangle\rangle-\alpha_t^2,\\
    G_{BB}(x-x',t)&=
    \langle \langle B(x,t)B(x',t)\rangle\rangle-\alpha_t^2,\\
    G_{AB}(x-x',t)&=
    \langle \langle A(x,t)B(x',t)\rangle\rangle-\alpha_t^2.
\end{align}
These actually coincide with
the connected correlations~\eqref{corr1}--\eqref{corr3} of the corresponding Poisson variables, since the contact term vanishes for $x\neq x'$.
Moreover, they can be readily expressed in terms of the fields $\eta_x$ and $\sigma_x$ introduced in Eqs.~\eqref{eq:def-eta} and~\eqref{eq:def-sigma} as
\begin{align}
    G_{AA}
    &=\frac14\left[
    \langle\sigma_x\sigma_{x'}\rangle
    +\langle\eta_x\eta_{x'}\rangle
    +\langle\sigma_x\eta_{x'}\rangle
    +\langle\eta_x\sigma_{x'}\rangle
    \right],\\
    G_{BB}
    &=\frac14\left[
    \langle\sigma_x\sigma_{x'}\rangle
    +\langle\eta_x\eta_{x'}\rangle
    -\langle\sigma_x\eta_{x'}\rangle
    -\langle\eta_x\sigma_{x'}\rangle
    \right],\\
    G_{AB}
    &=\frac14\left[
    \langle\sigma_x\sigma_{x'}\rangle
    -\langle\eta_x\eta_{x'}\rangle
    -\langle\sigma_x\eta_{x'}\rangle
    +\langle\eta_x\sigma_{x'}\rangle
    \right].
    \label{eq:particle-from-sigma-eta}
\end{align}
We now note that, under the exchange $A\leftrightarrow B$, $\sigma$ is even while $\eta$ is odd; yet, the probability law is invariant under this interchange because the diffusion constants and injection rates of the two species are equal.  It follows that every equal-time average containing one factor of $\eta$ and an otherwise even function of the fields vanishes, so that in particular
$\langle\sigma_x\eta_{x'}\rangle
=\langle\eta_x\sigma_{x'}\rangle=0.
$
Consequently, the task is reduced to that of computing (upon calling for brevity e.g.~$C_{\eta\eta}(x-x';t)= \langle\eta_x(t)\eta_{x'}(t)\rangle$)
\begin{equation}
G_{AA}=G_{BB}=\frac14(C_{\sigma\sigma}+C_{\eta\eta}),
\qquad
G_{AB}=\frac14(C_{\sigma\sigma}-C_{\eta\eta}).
\label{eq:G-sigma-eta}
\end{equation}

We next show that the leading large-distance behavior is actually determined by $C_{\eta\eta}$ alone. To this end, consider the exact evolution equation~\eqref{eq:sigma-exact} for $\sigma_x(t)$, whose Fourier transform with respect to the spatial variable $x$ reads
\begin{align}
&(\partial_t +Dk^2 + 2K\alpha_t) \tilde \sigma_k
= \tilde \jmath_k, \label{eq:sigma-fourier}\\
&\tilde \jmath_k = \int d^d x\, \mathrm{e}^{-\mathrm i k\cdot  x} \left\lbrace 
\frac K2\left[
\langle\sigma_x^2\rangle - \sigma_x^2
+\eta_x^2-\langle\eta_x^2\rangle
\right]+\xi_{\alpha,x}+\xi_{\beta,x} \right \rbrace,\label{eq:source}
\end{align}
which displays, at finite $K$ and nonzero density, the local relaxation rate $2K\alpha_t$. In the long-time limit, when the coefficient $\alpha_t$ is frozen at its stationary value $\alpha_\infty = \lim_{t\to \infty}\alpha_t$, 
the linear propagator associated to Eq.~\eqref{eq:sigma-fourier} reduces to
\begin{equation}
    \tilde{\mathcal G}^{(\sigma)}_k(t) = \mathrm e^{-D(k^2 + \xi_R^{-2})t}\Theta(t),
\qquad
\xi_R=\left(\frac{D}{2K\alpha_\infty}\right)^{1/2}.
\label{eq:reaction-length}
\end{equation}
Its direct contribution therefore decays exponentially on the reaction length $\xi_R$, while the full solution to Eq.~\eqref{eq:sigma-fourier} is formally obtained by temporal convolution as $\tilde \sigma_k = \tilde{\mathcal G}^{(\sigma)}_k * \tilde \jmath_k$. This does not imply, however, that the correlations of $\sigma_x$ decay exponentially at large distances, because the source $\tilde\jmath_k$ itself may carry long-ranged correlations. To identify them, we argue as follows:
\begin{enumerate}[(i)]
    \item Since the propagator $\tilde{\mathcal G}^{(\sigma)}_k$ is massive (see \cref{eq:reaction-length}), 
    $\sigma_x$ cannot develop long-ranged correlations of its own: any algebraic decay of $C_{\sigma\sigma}$ must be inherited from the source $\tilde\jmath_k$. Note that a slowly varying source is not averaged out by the convolution, but is rather followed adiabatically by $\sigma_x$ on time scales longer than $(2K\alpha_\infty)^{-1}$.
    \item  Among the terms of the source~\eqref{eq:source}, the noise $\xi_{\alpha,x}+\xi_{\beta,x}$ is local in space (see \cref{eq:averages-xi}), while the term $\propto\sigma_x^2$ only feeds $\sigma_x$ back into itself. Long-ranged correlations can thus only enter through the massless field $\eta_x$. Moreover, since the dynamics is invariant under the exchange $A\leftrightarrow B$, under which $\sigma_x$ is even while $\eta_x$ is odd, the latter can only appear in the equation for $\sigma_x$ through even combinations: indeed, \cref{eq:sigma-exact} contains $\eta_x$ only through $\eta_x^2-\langle\eta_x^2\rangle$, and iterating the convolution generates only further even functionals of $\eta$.
    \item The connected correlations of even functionals of $\eta$ at distant points, such as $\langle\eta_x^2\eta_{x'}^2\rangle-\langle\eta_x^2\rangle\langle\eta_{x'}^2\rangle$, involve at least two factors of the correlation between $x$ and $x'$. For a Gaussian field this follows from Wick's theorem, which gives $2C_{\eta\eta}^2(\rho)$, and more generally from power counting. 
    Hence, $C_{\sigma\sigma}$ decays at least as fast as $C_{\eta\eta}^2$, i.e., faster than $C_{\eta\eta}$ itself, provided that the latter vanishes at large distances --- which, as we show below, is indeed the case for $d>2$.
\end{enumerate}
This argument fixes the decay exponent of $C_{\sigma\sigma}$ (although not its amplitude); together
with the exact result for $C_{\eta\eta}$ derived below and the vanishing of the mixed terms $\langle\sigma_x\eta_{x'}\rangle$ shown above, 
it thus shows that the leading large-distance behavior of the particle--particle correlations is determined by $C_{\eta\eta}$ alone.

The difference field $\eta_x(t)$, by contrast, is massless, and its stochastic equation~\eqref{eta} is closed and can be solved exactly, as we do by standard methods in \ref{app:slow-field}.
Calling $\rho=\norm{x-x'}\gg 1$ the spatial separation, we find in particular its stationary two-point function to behave asymptotically as\footnote{We focus here and in the following on the case $d>2$, for which a well-defined NESS exists. 
By contrast, the growth of $C_{\eta\eta}$ in time for $d\leq 2$ signals the formation of ever-growing $A$-rich and $B$-rich domains, so that no stationary state is reached.}
\begin{equation}
    C_{\eta\eta}^{\rm ss}(\rho)
    \simeq
    \frac{\Gamma(d/2-1)J}{4\pi^{d/2}D} \frac{1}{\rho^{d-2}},
    \qquad d>2.
    \label{eq:corr-stationary}
\end{equation}
At $\rho\gg\xi_R$, since $C_{\sigma\sigma}={\mathcal O}(C_{\eta\eta}^2)={\mathcal O}(\rho^{2(2-d)})$ by the argument above, the leading long-distance contribution to Eq.~\eqref{eq:G-sigma-eta} is therefore given by
\begin{equation}
    G_{AA}^{\rm ss}(\rho)=G_{BB}^{\rm ss}(\rho)
    \simeq\frac14C_{\eta\eta}^{\rm ss}(\rho),
    \qquad
    G_{AB}^{\rm ss}(\rho)\simeq-\frac14C_{\eta\eta}^{\rm ss}(\rho).
    \label{eq:leading-G-from-eta}
\end{equation}
In particular, in three dimensions these become
\begin{equation}
    G_{AA}^{\rm ss}(\rho)=G_{BB}^{\rm ss}(\rho)
    \simeq\frac{J}{16\pi D\rho},
    \qquad
    G_{AB}^{\rm ss}(\rho)\simeq-\frac{J}{16\pi D\rho},
    \label{eq:3dss}
\end{equation}
indicating the presence of quasi-long-range order --- with the same-species correlations being positive, while the opposite-species correlations are negative (as expected).

Finally, while these relations are exact, the first-order correction to the leading large-distance behavior can be approximately computed following Ref.~\cite{ReyCardy1999}, as we further show in \ref{app:large-distance-correction}.

\subsection{Anomalous relaxation towards the stationary correlations}
A similar analysis, which we perform in \ref{app:relaxation}, 
reveals how
the correlation function $C_{\eta \eta}(\rho,t)$ approaches its stationary value $C_{\eta\eta}^{\rm ss}(\rho)$ given in Eq.~\eqref{eq:corr-stationary}:
\begin{equation}
C_{\eta\eta}(\rho,t)
=
C_{\eta\eta}^{\rm ss}(\rho)
-
\frac{4J}{(d-2)(8\pi D)^{d/2}}
\frac{1}{t^{(d-2)/2}}
+{\mathcal O}(t^{-d/2}),
\label{eq:eta_timecorr}
\end{equation}
valid for $Dt\gg\rho^2\gg1$.
In three dimensions, using again Eq.~\eqref{eq:G-sigma-eta} and 
discarding the contribution of $C_{\sigma\sigma}$ (which is subleading at large distances, being at most of order $C_{\eta\eta}^2$, see \cref{sec:correlations}),
this gives in particular
\begin{equation}
G_{AA}(\rho,t)=G_{BB}(\rho,t)
=
\frac{J}{16\pi D\rho}
-\frac{J}{(8\pi D)^{3/2}\sqrt{t}}
+{\mathcal O}(t^{-3/2}),
\label{eq:Gaa-t}
\end{equation}
and
\begin{equation}
G_{AB}(\rho,t)
=
-\frac{J}{16\pi D\rho}
+\frac{J}{(8\pi D)^{3/2}\sqrt{t}}
+{\mathcal O}(t^{-3/2}).
\label{eq:Gab-t}
\end{equation}
Interestingly, the same-species correlations approach their positive stationary value from below, whereas the opposite-species correlations approach their negative stationary value from above. Note that the relaxation law in Eq.~\eqref{eq:Gab-t} has also been predicted in~\cite{ArgyrakisBurlatskyClementOshanin2001} in terms of a heuristic approach based on the truncation of third-order correlation functions.

\section{Mean particle densities in the instantaneous-reaction limit}
\label{sec:density}

While the leading long-time and large-distance asymptotics obtained in the previous Section for the particle--particle correlation functions are exact for any value of the reaction rate $K$, in this Section we focus on the limit $K\to \infty$ to study the evolution of the average density of a single species.
To this end, one may first rewrite Eq.~\eqref{a} as
\begin{equation}
\label{mean-density}
\dot{\alpha}_t = \dot{\beta}_t = - K \left(\alpha^2_t + \langle \delta \alpha_x(t) \delta \beta_{x}(t)\rangle \right) + J ,
\end{equation}
where we used \cref{locals}.
In the limit $K \to \infty$, which corresponds to instantaneous reaction between any $A$ and $B$ appearing at the same site at the same moment, it appears from Eq.~\eqref{mean-density} that
\begin{equation}
    \alpha_t^2 + \langle \delta \alpha_x(t) \delta \beta_{x}(t)\rangle = 0 .
    \label{eq:perfect-reaction}
\end{equation}

However, this last equation is not closed. 
To make progress, we now put forward a ``local-segregation'' assumption: since any pair $A$--$B$ coalesces immediately, then locally (i.e.~at a given point $x$) the surviving population will essentially be composed of either particles $A$ or $B$ alone~\cite{OvchinnikovBurlatskii1986}.
Under this assumption, 
one may identify the local total density with the magnitude of the difference field, $\alpha_x(t)+\beta_x(t)\simeq|\eta_x(t)|$, so that in terms of the fluctuation fields introduced in \cref{eq:def-eta,eq:def-sigma}, one has
\begin{equation}
    \label{eq:sigma-segregation}
    \sigma_x(t) \simeq |\eta_x(t)| - 2\alpha_t.
\end{equation}
Taking the average of both sides and recalling that $\langle\sigma_x(t)\rangle=0$ by definition, one finds
\begin{equation}
\label{eq:densityclosure-new}
    \alpha_t \simeq \frac12\langle|\eta_x(t)|\rangle. 
\end{equation}
We stress that \cref{eq:densityclosure-new} is a local-equilibrium closure for the physical one-point density: unlike the exact correlations obtained in the previous Section, it is not itself an exact identity of the Poisson representation\footnote{One can check that this closure is nonetheless consistent with the exact relation~\eqref{eq:perfect-reaction}: taking the square of \cref{eq:sigma-segregation} and then its average gives $\langle\sigma_x^2(t)\rangle=\langle\eta_x^2(t)\rangle-4\alpha_t^2$, which actually coincides with the identity~\eqref{eq:perfect-reaction} once rewritten in terms of $\sigma_x(t)$ and $\eta_x(t)$ using \cref{eq:def-eta,eq:def-sigma}.}. 
In particular, it rests on identifying the auxiliary (complex) Poisson fields $\alpha_x,\beta_x$ with the actual (real and non-negative) local populations $A(x),B(x)$, which holds rigorously only on average via \cref{eq:factorial-moments} --- which implies $\langle \langle A(x) \rangle \rangle = \langle \langle B(x) \rangle \rangle = \langle \alpha_x(t)\rangle = \alpha_t $.

Next, in the spirit of Ref.~\cite{ReyCardy1999}, we further approximate $\eta_x(t)$ as a (real) Gaussian field\footnote{Strictly speaking, the noise $f$ 
in the Langevin equation~\eqref{eta} for $\eta_x(t)$ is Gaussian but multiplicative, with instantaneous amplitude $2K\alpha_x(t)\beta_x(t)$: the It\=o prescription ensures that only its average $2(J-\dot\alpha_t)$ enters the two-point function of $\eta$, which is therefore exact, but higher-order cumulants of $\eta$ are in general affected by the fluctuations of this amplitude. Here we neglect them, i.e.~we approximate $\eta$ as a real Gaussian field with the exact two-point function~\eqref{ee}.\label{foot:gaussian}}.
In particular, we  use the property  $\left\langle |y|\right\rangle = \sqrt{2\left\langle y^2 \right\rangle/\pi}$ of Gaussian zero-mean random variables to express
\begin{equation}
    \alpha_t\simeq \sqrt{\frac{\langle\eta_x^2(t)\rangle}{2\pi}}.
    \label{eq:segregation}
\end{equation}
The problem is thus reduced to the analysis of the slow-field correlation function at equal points and its approach to the stationary state, which we perform exactly in \ref{app:density}.
For $d>2$, the resulting $K=\infty$ local-segregation prediction is
\begin{equation}
\langle\langle A(x;t\to \infty ) \rangle\rangle =   \alpha_{\infty} 
\simeq
\sqrt{\frac{JW_d}{4\pi dD}} , \qquad W_d=\int_0^\infty dz\,e^{-z}I_0^d(z/d),
\label{eq:nss}
\end{equation}
where $I_0(x)$ is the modified Bessel function of the first kind. 
Interestingly, in $d=3$ the Watson integral $W_d$ takes the compact (and quite non-trivial) form
\begin{equation}
W_3 = \frac{\sqrt{6}}{32 \pi^3} \Gamma\left(\frac{1}{24}\right)  \Gamma\left(\frac{5}{24}\right)  \Gamma\left(\frac{7}{24}\right)  \Gamma\left(\frac{11}{24}\right) .
\end{equation}
Similarly, one shows that, in $d$-dimensional systems (with $d \geq 3$), $\alpha_t$ approaches its stationary value as
\begin{equation}
\langle\langle A(x;t ) \rangle\rangle = 
\alpha_t
\simeq
\alpha_\infty\left[
1-\frac{4d}{(d-2)W_d(8\pi)^{d/2}}
\frac{1}{(Dt)^{(d-2)/2}}
+o\left(t^{-(d-2)/2}\right)
\right],
\label{eq:ntime}
\end{equation}
i.e.~as a slow power-law with $d$-dependent exponent.

\subsection{A qualitative picture of the stationary state}

\begin{figure}
    \centering
    \includegraphics[width=0.8\linewidth]{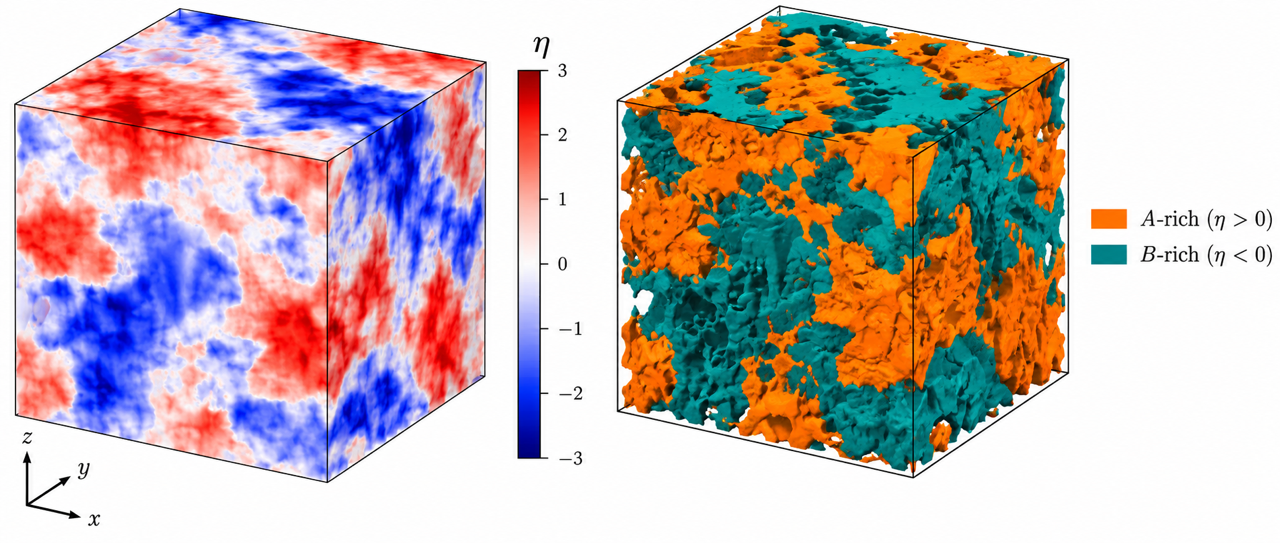}
    \caption{Stationary state in $d=3$ within the local-segregation picture of \cref{sec:density}. 
    Left: a realization of the stationary lattice Edwards--Wilkinson field $\eta_x$, obeying $\partial_t\eta_x=D\triangle\eta_x+\zeta_x(t)$ with Gaussian white noise $\langle\zeta_x(t)\zeta_{x'}(t')\rangle=2J\delta_{x,x'}\delta(t-t')$ (i.e.~the Gaussian approximation of Eq.~\eqref{eta}), 
    on a periodic cubic lattice of side $L=96$ (with the zero mode removed).
    Positive (negative) values represent the local density of $A$ ($B$) particles.
    Right: corresponding sign map, with $A$-occupied sites in orange and $B$-occupied sites in green. 
    Equivalently, the field is sampled from the Gaussian measure with the exact stationary two-point function of $\eta_x$, i.e.~\cref{ee} for $t\to\infty$; in particular, this is not a simulation of the actual reaction--diffusion process.}
    \label{fig:3dEW}
\end{figure}

Finally,
the local-segregation assumption also provides a simple (although approximate) way of visualizing the stationary state. Indeed, since $\alpha_x-\beta_x=\eta_x$ exactly, Eq.~\eqref{eq:sigma-segregation} implies that sites with $\eta_x>0$ are occupied only by $A$ particles, with local density $\eta_x$, while sites with $\eta_x<0$ are occupied only by $B$ particles, with local density $|\eta_x|$. Within this approximation, a configuration of the field $\eta_x$ thus directly represents the spatial distribution of the two species.

In Fig.~\ref{fig:3dEW} we show such a configuration in $d=3$, drawn from the Gaussian measure with the exact stationary two-point function of $\eta_x$, i.e.~\cref{ee} for $t\to\infty$, consistently with the Gaussian approximation introduced above (see footnote~\ref{foot:gaussian}). Such a measure can be sampled exactly in Fourier space, without simulating the actual particle dynamics.
Note that the pair correlations of this field at distinct sites are exact, because Eq.~\eqref{eq:G-sigma-eta} implies $G_{AA}+G_{BB}-2G_{AB}=C_{\eta\eta}$, while its identification with the local populations rests on the same approximation underlying Eq.~\eqref{eq:nss}. 
The figure therefore captures the two-point statistics of the composition fluctuations, but not the discreteness and non-Gaussian features of actual particle configurations (which would require large-scale, particle-based Monte Carlo simulations which lie beyond the scope of this work).

Interestingly, in contrast with the low-dimensional case, where $A$-rich and $B$-rich domains grow without bound, we observe that in $d=3$ neither species prevails on large scales: $A$-rich and $B$-rich regions remain intertwined rather than forming segregated domains, despite the slow $1/\rho$ decay of correlations unveiled in \cref{sec:correlations}.

\section{Conclusions}
\label{sec:conclusions}

We have studied a minimal reaction--diffusion system with two species, $A$ and $B$, which perform independent random walks on sites of a $d$-dimensional (with $d \geq 3$) hypercubic lattice, react irreversibly as $A+B\to \varnothing$ at rate $K$ when an $A$ and a $B$ occupy the same lattice site, and are being continuously introduced at the sites of the lattice at equal rates by external sources, completely at random and independently of each other. Although the microscopic dynamics is entirely local and contains no long-ranged interactions, the stationary state develops scale-free spatial correlations. Within the Gardiner--Chaturvedi Poisson representation, their origin becomes particularly transparent: the difference between the local $A$ and $B$ populations constitutes a reaction-neutral (soft) diffusive mode. Random injection continuously excites this mode, while annihilation cannot relax it directly.

The resulting correlations~\eqref{eq:leading-G-from-eta}--\eqref{eq:3dss} have opposite signs for same-species and opposite-species pairs, and in three dimensions they acquire a Coulomb-like spatial dependence. The same soft mode is responsible for the anomalously slow algebraic approach~\eqref{eq:Gaa-t}--\eqref{eq:Gab-t} to the stationary state. In the instantaneous-reaction limit ($K\to \infty$), an additional local-segregation approximation also gives a closed-form prediction for the stationary particle density and its approach to the stationary state (\cref{eq:ntime}); testing this approximation against simulations would be useful.

From the viewpoint of the Doi--Peliti and Poisson-representation methods, the model thus provides a rare and useful benchmark: a microscopic many-particle process simple enough to expose an exactly solvable massless stochastic sector, yet rich enough to evolve toward a genuinely unusual nonequilibrium stationary state.

A natural perspective is offered by the experimentally relevant $A + A\to \varnothing$ reaction with external pumping of immobile $A$'s, as encountered, for example, in excimer kinetics~\cite{Benderskii1976,Benderskii1981}. When annihilation proceeds by long-range transfer, with probability decreasing as $r^{-n}$, the stationary density is known to depend anomalously on the pumping intensity, $c_A\sim J^{d/(d+n)}$~\cite{Oshanin1994}, rather than following the conventional mean-field law. For $d=3$ and $n=6$ this prediction agrees with the experimental observations made in~\cite{Benderskii1976,Benderskii1981}. The intriguing issue, however, is not only the mean density but the spatial organization of the surviving particles. Since the $A$'s do not move, any emerging order must be created entirely by selective annihilation: close or otherwise strongly interacting pairs disappear preferentially, progressively producing anticorrelations and depletion regions around the survivors. Continuous random pumping works against this tendency by constantly introducing new particles, suggesting a nontrivial stationary balance between creation of disorder and reaction-induced ordering. How precisely this order develops its pair correlations --- including characteristic spatial scales and dependence on pumping intensity and interaction range --- appears to be an especially interesting open problem. Extending the stochastic approach developed here to this class of long-range $A+A$ reactions may provide a way of addressing it.

\section*{Acknowledgments}
This research was funded 
in part by the Austrian Science Fund (FWF) 10.55776/PAT4516725. A.S.~is the principal investigator on this grant.
During the preparation of this manuscript, the authors used Claude (Anthropic, Opus~5.5) to help check calculations and arguments and to reword a few passages, and ChatGPT (OpenAI, GPT-5) to generate the code used to produce \cref{fig:3dEW}. 
The authors reviewed, validated and critically assessed all AI-assisted outputs and take full responsibility for the content of the manuscript.

\appendix
\addtocontents{toc}{\fixappendix}

\section{The Gardiner--Chaturvedi method}

\subsection{Reminder of the method}
\label{app:GC-method}
Here we briefly recall the main steps of the Gardiner--Chaturvedi method~\cite{GardinerChaturvedi1977,Gardiner2009},
focusing on the single-variable case for simplicity. Consider the master equation for a population $m(t)$,
\begin{equation}
    \partial_t \mathcal P(m, t)=\sum_r\left[a_r\left(m-\nu_r\right) \mathcal P\left(m-\nu_r, t\right)-a_r(m) \mathcal P(m, t)\right],
    \label{eq:ME}
\end{equation}
where $\nu_r$ are all possible population changes, and $a_r$ the corresponding rates. 
As it is well known, averaging over $\mathcal P(m, t)$ to get the evolution of the moments of $m(t)$ generally leads to a hierarchy of coupled equations, which is not closed whenever the rates $a_r$ are nonlinear (e.g.~$m(m-1)$).
The idea behind the method is thus to introduce the transformation
\begin{equation}
    \mathcal P(m, t)=\oint_C d \phi \, P_m(\phi) f(\phi, t)  ,
\end{equation}
where $ \phi \in \mathbb{C} $, and $ P_m(\phi)=\frac{\phi^m}{m!} e^{-\phi} $ is the standard Poissonian distribution. This is useful thanks to two properties of the Poissonian distribution, namely:
\begin{enumerate}
    \item $m P_m(\phi)=\phi P_{m-1}(\phi)$,
    \item $\partial_\phi P_m(\phi)=P_{m-1}(\phi)-P_m(\phi)$.
\end{enumerate}
Using these properties,
upon integrating by parts and choosing the (complex) contour $C$ so that all boundary terms vanish, one can in fact turn the master equation~\eqref{eq:ME} into a partial differential equation for $f(\phi,t)$. 
In particular, for elementary mass-action reactions involving at most two reactant particles (so that the rates $a_r$ are at most quadratic in $m$) and at most two product particles, the resulting equation contains derivatives of at most second order, and thus takes the Fokker--Planck form
\begin{equation}
    \label{eq:fpe}
    \partial_t f(\phi, t)=-\partial_\phi[A(\phi) f]+\frac{1}{2} \partial_\phi^2[B(\phi) f],
\end{equation}
where $A(\phi)$ and $B(\phi)$ depend on the particular form of the rates $a_r$. 

One can now use Eq.~\eqref{eq:fpe} to compute the moments of $m $, without having to solve the master equation~\eqref{eq:ME}. 
In this respect, an interesting property is the link between factorial moments of $m $ and standard moments of $\phi$. Indeed, thanks to the property
\begin{equation}
    \langle m(m-1)(m-2) \ldots(m-k+1)\rangle_{\operatorname{Poisson}(\phi)}=\sum_{m=0}^{\infty} m(m-1) \ldots(m-k+1) P_m(\phi)=\phi^k
\end{equation}
of Poissonian distributions,
one can show that
\begin{equation}
    \langle m(m-1) \ldots(m-k+1)\rangle_t=\oint_{C} \phi^k f(\phi, t)\, d \phi=\left\langle\phi^k\right\rangle_f ,
\end{equation}
where the average on the l.h.s.~is intended over $\mathcal P(m, t)$.

Note that $f(\phi,t)$ is not a probability distribution, because it can in general be negative or even complex.
However, one usually focuses on the moments directly, so that the task of anti-transforming $f(\phi,t)$ back to $\mathcal{P}(m,t)$ can be avoided entirely.
In practice, to emancipate from $f(\phi,t)$, it is often
useful to step from the FPE~\eqref{eq:fpe} to the corresponding Langevin equation
\begin{equation}
    \partial_t \phi=A(\phi)+\sqrt{B(\phi)} \xi(t),
\end{equation}
with $ \left\langle\xi(t) \xi\left(t^{\prime}\right)\right\rangle=\delta\left(t-t^{\prime}\right)$, or equivalently 
\begin{equation}
    \partial_t \phi=A(\phi)+ \zeta(t),
\end{equation}
where the multiplicative Gaussian noise $\zeta (t) \equiv \sqrt{B(\phi)} \xi(t)$
has zero mean and correlations
\begin{equation}
    \left\langle\zeta(t) \zeta\left(t^{\prime}\right)\right\rangle=\left\langle B(\phi(t)) \xi(t) \xi\left(t^{\prime}\right)\right\rangle
    =\langle B(\phi(t))\rangle \delta\left(t-t^{\prime}\right).
    \label{eq:ito-decoupling}
\end{equation}
The simplification above stems from the It\={o} prescription: the only mild requirement is that $B(\phi(t))$ be non-anticipating, i.e.\ that it depend only on the noise history up to time $t$.
Note also that $B(\phi)$ need not be positive, 
in which case the noise $\zeta(t)$ is imaginary and $\phi$ becomes complex-valued (for instance, for the reaction $A+B\to\varnothing$ considered in this work, the noise correlation matrix in Eq.~\eqref{eq:averages-xi} is not positive semidefinite).

\subsection{Calculations leading to Eq.~\eqref{eq:PDE-F}}
\label{app:PDE-F}
Here we report the steps leading from the master equation~\eqref{master} to the Fokker--Planck-like equation~\eqref{eq:PDE-F}, thanks to the transformation~\eqref{poisson}.
Substituting the latter into Eqs.~\eqref{diffusion}, \eqref{reaction}, and~\eqref{generation}, and performing the integration by parts, we get
\begin{align}
\label{diffusion2}
\underline{\cal D} P_t(A,B) &= - \frac{D}{l^2} \int \sum_x \prod_{y,y \neq x} d\alpha_y d\beta_y \frac{\exp(-\alpha_y) \alpha^{A(y)}_y}{A(y)!} \, \frac{\exp(-\beta_y) \beta^{B(y)}_y}{B(y)!}  d\alpha_x d\beta_x \\
&\quad \times \frac{\exp(-\alpha_x) \alpha^{A(x)}_x}{A(x)!} \, \frac{\exp(-\beta_x) \beta^{B(x)}_x}{B(x)!} \left(\frac{\partial }{\partial \alpha_x} \triangle_x \alpha_x + \frac{\partial }{\partial \beta_x} \triangle_x \beta_x\right) 
 F_t(\alpha,\beta) ,\n
\end{align}
where
$\triangle_x \alpha_x$ (and similarly, $\triangle_x \beta_x$) is the $d$-dimensional lattice Laplacian operator,
\begin{equation}
\label{lap}
\triangle_x \alpha_x = \sum_{e_x} \alpha_{x + e_x} - 2 d \alpha_x .
\end{equation}
Further on, the contribution due to reaction reads
\begin{align}
\label{reaction2}
\underline{\cal R} P_t(A,B) &= K \int \sum_x \prod_{y,y \neq x} d\alpha_y d\beta_y \frac{\exp(-\alpha_y) \alpha^{A(y)}_y}{A(y)!} \, \frac{\exp(-\beta_y) \beta^{B(y)}_y}{B(y)!}  d\alpha_x d\beta_x \\
&\quad \times \frac{\exp(-\alpha_x) \alpha^{A(x)}_x}{A(x)!} \, \frac{\exp(-\beta_x) \beta^{B(x)}_x}{B(x)!} \left(\frac{\partial}{\partial \alpha_x} + \frac{\partial}{\partial \beta_x} - \frac{\partial^2}{\partial \alpha_x \partial \beta_x}\right) \alpha_x \beta_x F_t(\alpha,\beta) ,\n
\end{align}
and finally, the contribution due to the random input of particles takes the form
\begin{align}
\label{generation2}
\underline{\cal G} P_t(A,B) &= - \int \sum_x \prod_{y,y \neq x} d\alpha_y d\beta_y \frac{\exp(-\alpha_y) \alpha^{A(y)}_y}{A(y)!} \, \frac{\exp(-\beta_y) \beta^{B(y)}_y}{B(y)!} d\alpha_x d\beta_x \nonumber\\
&\quad \times \frac{\exp(-\alpha_x) \alpha^{A(x)}_x}{A(x)!} \, \frac{\exp(-\beta_x) \beta^{B(x)}_x}{B(x)!} J\left( \frac{\partial}{\partial \alpha_x} +  \frac{\partial}{\partial \beta_x}\right) F_t(\alpha,\beta) .
\end{align}
Gathering all three contributions then leads to Eq.~\eqref{eq:PDE-F}.

\section{Stationary correlations of the slow mode}
\label{app:slow-field}
In this Appendix we analyze the local difference $\eta_x(t)$ of the Poisson fields, which obeys Eq.~\eqref{eta}.
Note that the latter has the form of the Edwards--Wilkinson equation~\cite{EdwardsWilkinson1982} (albeit with a multiplicative noise, see footnote~\ref{foot:gaussian}), which has been extensively studied before (see, e.g., Refs.~\cite{BarabasiStanley1995,Krug1997}), most notably for growing interfaces in dimensions $d = 1$ and $2$.
Yet, here we will be concerned 
with the case $d \geq 3$, and find it expedient  to discuss some statistical properties of $\eta_x(t)$ for arbitrary $d$.
In the first part of this calculation, we will not be interested in taking the continuum limit but rather remain
on the lattice, hence without loss of generality we will set $l = 1$ so that all $x_j$'s are integers. A complementary derivation in the continuum limit is presented in \ref{sec:continuum-asym} below.

First, the formal solution of the linear equation~\eqref{eta} can be straightforwardly obtained by standard methods. For the subsequent correlation formulas we assume $\eta_x(0)=0$ (otherwise the propagated initial condition would have to be added explicitly). Under this assumption, the solution reads
\begin{equation}
\eta_x(t) = \frac{1}{(2 \pi)^d} \int_{-\pi}^{\pi} \ldots \int_{-\pi}^{\pi}  \int^t_0 d\tau {\tilde f}_k(\tau) \prod_{j=1}^d \mathrm e^{- i k_j x_j + 2 D (t-\tau)\left[\cos(k_j)-1\right]} dk_j ,
\end{equation}
where ${\tilde f}_k(\tau)$ denotes the Fourier-transformed noise (with zero average)
\begin{equation}
{\tilde f}_k(\tau) = \sum_{y} \exp\left(i \sum_{j=1}^d k_j y_j\right) f(y,\tau).
\end{equation}
Similarly, the two-point function
can be straightforwardly calculated
to give
\begin{align}
&\langle \eta_x(t) \eta_{x'}(t) \rangle 
= \frac{1}{(2 \pi)^{2 d}} \int^t_0 \int^t_0 d\tau_1  d\tau_2  
\int_{[-\pi,\pi]^{2d}}
\prod_{j=1}^d  dk_j dk'_j  \, \langle {\tilde f}_k(\tau_1) \tilde f_{k'}(\tau_2) \rangle 
\nonumber\\ &\qquad\qquad \qquad \times 
\mathrm e^{- i \sum_{j=1}^d k_j x_j - i \sum_{j=1}^d k'_j x'_j + 2 D (t-\tau_1)\sum_{j=1}^d\left[\cos(k_j)-1\right]+ 2 D (t-\tau_2) \sum_{j=1}^d\left[\cos(k'_j)-1\right]} \nonumber\\
&= 
\int^t_0 d\tau \frac{2 \left(J - \dot{\alpha}_{\tau} \right)  }{(2 \pi)^{2 d}}
\int_{[-\pi,\pi]^{2d}}
\prod_{j=1}^d  dk_j dk'_j 
\sum_y 
\mathrm e^{ - i  k_j (x_j - y_j) - i  k'_j (x'_j - y_j) + 2 D (t - \tau) \left[\cos(k_j ) + \cos(k'_j ) - 2\right] }
\nonumber\\
&= 2 \int^t_0 d\tau \left(J - \partial_{\tau} \langle \alpha_x(\tau) \rangle\right) \mathrm e^{- 4 d D (t - \tau)}   \sum_y \prod^d_{j=1} I_{x_j-y_j}\left(2 D (t- \tau)\right) I_{x'_j-y_j}\left(2 D (t- \tau)\right) \nonumber\\
&= 2 \int^t_0 d\tau \left(J - \dot{\alpha}_{\tau} \right) \mathrm e^{- 4 d D (t - \tau)} \prod^d_{j=1} I_{x_j-x'_j}\left(4 D (t- \tau)\right) ,
\label{ee}
 \end{align}
 where $I_{\nu}(x)$ is the modified Bessel function of the first kind. 
 
The asymptotic behavior of the expression in the last line of \eqref{ee} can be conveniently accessed by introducing the Laplace transform with respect to time of the correlation function 
 $\langle \eta_x(t) \eta_{x'}(t) \rangle$, namely
 \begin{align}
&{\cal L}_{\lambda} \left\{\langle \eta_x(t) \eta_{x'}(t) \rangle\right\} = \int^{\infty}_0 \mathrm e^{ - \lambda t} \langle \eta_x(t) \eta_{x'}(t) \rangle dt 
= 2 {\cal L}_{\lambda} \left\{J - \dot{\alpha}_{\tau} \right\} {\cal L}_{\lambda} \left\{  \mathrm e^{- 4 d D t }  \prod^d_{j=1} I_{x_j-x'_j}\left(4 D t\right)
\right\} \nonumber\\
&= 2 \left(\frac{J}{\lambda} - \lambda \alpha_{\lambda} + \alpha_0\right) \int^{\infty}_0 \frac{dz}{\lambda + 4 d D} \exp\left(- z \right) \prod_{j = 1}^d I_{x_j-x'_j}
\left(\frac{4 D z}{4 d D + \lambda}\right) ,
\label{b}
\end{align}
where $\alpha_{\lambda}$ denotes the Laplace transform of $\alpha_t$, and $\alpha_0=\alpha_{t=0}$.
%
Let us then focus
on the leading long-time ($\lambda \to 0$) behavior of two factors in the last line of~\eqref{b}. Since the time derivative 
$\dot{\alpha}_{\tau}$ evidently 
vanishes as $\tau \to \infty$, the leading long-time behavior of the first multiplier is given by $2 J/\lambda$. 
To understand the long-time behavior of the second multiplier, it suffices to notice that it is simply the 
Laplace-transformed probability $G_t(\{x_j-x'_j\}|\{0\})$ of finding a particle, which performs a continuous-time random walk (with diffusion coefficient $2 D$)
between the neighboring sites of a $d$-dimensional hyper-cubic lattice, at position $\{x_j-x'_j\}$ at time $t$, given that it started its random walk at $t = 0$ at the origin. Here we will merely state some results which we will need in what follows.

First of all, we notice that the Laplace-transformed $G_{t}(\{x_j-x'_j\}|\{0\})$  is divergent as $\lambda \to 0$ for $d=1$ and $d=2$.  
More precisely, for $\{x_j-x'_j\}$ fixed and $\lambda \to 0$, we have
\begin{equation}
G_{\lambda}(\{x_j-x'_j\}|\{0\}) = \frac{1}{\sqrt{8 D \lambda}} + o\left(\lambda^{-1/2}\right),
\end{equation}
and 
\begin{equation}
G_{\lambda}(\{x_j-x'_j\}|\{0\}) = - \frac{1}{8 \pi D} \ln(\lambda)  + o\left(\ln(1/\lambda)\right),
\end{equation}
for one- and two-dimensional systems, respectively. Consequently, the exact leading asymptotic long-time behavior of the correlation function 
$\langle \eta_x(t) \eta_{x'}(t) \rangle$ follows as
\begin{equation}
\langle \eta_x(t) \eta_{x'}(t) \rangle =  J \left(\frac{2 t}{\pi D}\right)^{1/2} + o\left(t^{1/2}\right) ,
\end{equation}
for $d = 1$, and
\begin{equation}
\langle \eta_x(t) \eta_{x'}(t) \rangle = \frac{J}{4 \pi D} \ln(t) + o\left(\ln(t)\right),
\end{equation}
for $d = 2$, provided that $D t \gg \rho^2$, where 
\begin{equation}
\rho = \sqrt{\sum_{j=1}^d \left(x_j-x'_j\right)^2} .
\end{equation}
Further on, 
for $d \geq 3$ the Laplace-transformed $G_{t}(\{x_j-x'_j\}|\{0\})$
approaches a stationary value as $\lambda \to 0$:
\begin{equation}
G_{\lambda=0}(\{x_j-x'_j\}|\{0\}) = \frac{1}{4 d D}\int^{\infty}_0 dz \exp\left(- z \right) \prod_{j = 1}^d I_{x_j-x'_j}\left(\frac{z}{d}\right) .
\end{equation}  
Using the analysis of Ref.~\cite{Montroll1965} we have that, for $\rho \to \infty$ and $d \geq 3$, 
\begin{equation}
G_{\lambda=0}(\{x_j-x'_j\}|\{0\}) = \frac{\Gamma(d/2-1)}{8 \pi^{d/2} D} \frac{1}{\rho^{d-2}} + o\left(\frac{1}{\rho^{d-2}}\right) ,
\end{equation}
so that the steady-state correlation function $\langle \eta_x(t=\infty) \eta_{x'}(t=\infty) \rangle$ of the Poisson fields  decays, as a function of the distance between the sites $x$ and $x'$, as
\begin{equation}
\langle \eta_x(t=\infty) \eta_{x'}(t=\infty) \rangle = \frac{\Gamma(d/2-1) J}{4 \pi^{d/2} D} \frac{1}{\rho^{d-2}} + o\left(\frac{1}{\rho^{d-2}}\right) .
\label{eq:asymp-discrete}
\end{equation}
This justifies the result reported in Eq.~\eqref{eq:corr-stationary}.

\subsection{Alternative derivation within the continuum limit}
\label{sec:continuum-asym}

For future reference, it proves useful to re-derive 
the asymptotic result~\eqref{eq:asymp-discrete}
within the continuum limit, which is expected to correctly capture the behavior at separations much larger than the lattice spacing, i.e.~$\rho \gg l$. To this end, we go back to Eq.~\eqref{eta} which describes the evolution of the slow field $\eta_x(t)$, where the lattice Laplacian $\triangle_x$ has been replaced by its continuum limit $l^2 \triangle$. 
Its solution reads
\begin{equation}
    \eta_x(t) = \int \frac{d^d k}{(2 \pi)^{d}} \mathrm e^{i k \cdot x}\int_0^t d\tau\, \mathrm e^{-Dk^2 (t-\tau)}\tilde f_k(\tau),
\end{equation}
where the noise term $\tilde f_k(t) = \int d^d x \, \mathrm e^{-i   k\cdot  x} f(x,t) $
has the two-point function (see Eq.~\eqref{eq:f-corr})
\begin{equation}
    \left< \tilde f_k(t)\tilde f_{k'}(t') \right> = 2(J-\partial_t \alpha_t )\delta(t-t') \delta^d(k+k'),
\end{equation}
with the delta distribution normalized in Fourier space as $\int  \frac{d^d k}{(2 \pi)^{d}} \delta^d (k)=1$.
The two-point function of $\eta_x(t)$ at equal times immediately follows as
\begin{equation}
    \langle \eta_x(t) \eta_{x'}(t) \rangle = 2\int \frac{d^d k}{(2 \pi)^{d}} \mathrm e^{i k \cdot (x-x')} \int_0^t d\tau\, \mathrm e^{-2Dk^2 (t-\tau)} (J-\partial_\tau \alpha_\tau ).
    \label{eq:relative-diff}
\end{equation}
As in the previous Section, it is convenient to take the Laplace transform (from $t$ to $\lambda$) of the last expression to obtain
\begin{align}
    {\cal L}_{\lambda} \left\{\langle \eta_x(t) \eta_{x'}(t) \rangle\right\} = 2 {\cal L}_{\lambda} \left\{J - \dot{\alpha}_{\tau} \right\} \cdot \int \frac{d^d k}{(2 \pi)^{d}} \frac{e^{i k\cdot  (x-x')}}{\lambda + 2 D k^2}.
    \label{eq:laplace-continuum}
\end{align}
Again, at long times one has $\dot{\alpha}_{\tau} \simeq 0$, so that ${\cal L}_{\lambda} \left\{J - \dot{\alpha}_{\tau}\right\}  \sim J/\lambda$, so we turn to the analysis of the integral in the second term, focusing on the limit $\lambda \to 0$. To this end, we step to spherical coordinates and we use the known angular integral~\cite{Venturelli_2022,venturelli2025}
\begin{equation}
    \int \frac{\dd{\Omega_d}}{(2\pi)^d} e^{i {k}\cdot {r}} = \frac{J_{d/2-1}(kr) }{(2\pi)^{d/2} (kr)^{d/2-1} } \; ,
    \label{eq:besselprop}
\end{equation}
where $\dd{\Omega_d}$ is the differential solid angle in $d$ dimensions, and $J_\nu(z)$ is the Bessel function of the first kind, to rewrite
\begin{align}
    \int \frac{d^d k}{(2 \pi)^{d}} \frac{e^{i k\cdot  (x-x')}}{ k^2} &= \int_0^\infty dk \, k^{d-3} \frac{J_{d/2-1}(k\rho) }{(2\pi)^{d/2} (k\rho)^{d/2-1} }\n\\
    &= \rho^{2-d} \int_0^\infty dp \, p^{d/2-2} \frac{J_{d/2-1}(p)}{(2\pi)^{d/2}} = \rho^{2-d} \frac{\Gamma(d/2-1)}{4\pi^{d/2}},
\end{align}
where in the second line we applied the change of variables $p=k\rho$ and then we used a known (formal) identity~\cite{table}. This proves that the limit for $\lambda \to 0$ of the $k$-integral in Eq.~\eqref{eq:laplace-continuum} is actually finite for $d>2$. Under this assumption, we find that for $\lambda \to 0$
\begin{equation}
    {\cal L}_{\lambda} \left\{\langle \eta_x(t) \eta_{x'}(t) \rangle\right\} \sim \frac{J}{\lambda D} \rho^{2-d} \frac{\Gamma(d/2-1)}{4\pi^{d/2}},
\end{equation}
meaning that the two-point function attains a stationary value ---
which of course coincides with the asymptotic expression~\eqref{eq:asymp-discrete} found within the discrete calculation of Ref.~\cite{Montroll1965}. Note that here there was no need to take any limit for large $\rho$, since the requirement $\rho \gg l$ was already implicit when we took the continuum limit in Eq.~\eqref{eta}.

\section{First large-distance correction to the spatial correlations}
\label{app:large-distance-correction}

The argument presented in Section~\ref{sec:correlations} isolates the leading algebraic term in the particle--particle correlation functions.  However, it is interesting to see explicitly how the slow field $\eta_x(t)$ induces an algebraic correction in the nominally fast 
sector.  In the stationary long-wavelength regime, Eq.~\eqref{eq:sigma-exact} ruling the evolution of $\sigma_x(t)$ reads
\begin{align}
0={}&D\triangle\sigma-2K\alpha_{\infty}\,\sigma -\frac K2\left[
\sigma^2-\langle\sigma^2\rangle
-\eta^2+\langle\eta^2\rangle
\right]+\text{(noise)},
\end{align}
where again we wrote for simplicity $\alpha_{\infty}\equiv \alpha_{t\to\infty}$.
For variations on a length $L\gg\xi_R$ (see \cref{eq:reaction-length}), the diffusion term is smaller than the linear reaction term by a factor of order $\xi_R^2/L^2$.  To the first nonlinear order we may also neglect $\sigma^2$, since $\sigma$ itself is already generated at second order in the slow field.  Keeping the $\eta^2$ forcing then gives
\begin{equation}
2K\alpha_{\infty}\,\sigma
\simeq
\frac K2\left[\eta^2-\langle\eta^2\rangle\right],
\end{equation}
and therefore
\begin{equation}
\sigma
\simeq
\frac{1}{4\alpha_{\infty}}
\left[\eta^2-\langle\eta^2\rangle\right].
\label{eq:sigma-slaved}
\end{equation}
This is the analogue, for the present driven problem, of the Rey--Cardy elimination of a fast reaction-controlled variable in favor of the slow conserved field~\cite{ReyCardy1999}.

Now, we
further approximate $\eta$ as a Gaussian field with the exact two-point function~\eqref{ee}
(see also footnote~\ref{foot:gaussian}). Hence, Wick's theorem gives
\begin{align}
C_{\sigma\sigma}(\rho)
\simeq
\frac{1}{16\alpha_{\infty}^2}
\left\langle
[\eta_x^2-\langle\eta^2\rangle]
[\eta_{x'}^2-\langle\eta^2\rangle]
\right\rangle =
\frac{1}{16\alpha_{\infty}^2}\,2C_{\eta\eta}^2(\rho)
=
\frac{1}{8\alpha_{\infty}^2}C_{\eta\eta}^2(\rho).
\end{align}
Substitution into Eq.~\eqref{eq:G-sigma-eta} finally gives the first correction to the particle--particle correlation functions as
\begin{align}
&G_{AA}=G_{BB}
\simeq
\frac14C_{\eta\eta}
+\frac{1}{32\alpha_{\infty}^2}C_{\eta\eta}^2+\cdots,\\
&G_{AB}
\simeq
-\frac14C_{\eta\eta}
+\frac{1}{32\alpha_{\infty}^2}C_{\eta\eta}^2+\cdots.
\end{align}
We stress that, while the first term is fixed by the exact massless sector (see Section~\ref{sec:correlations}), the displayed second term is an approximate long-wavelength slaving expansion, and is not an additional exact microscopic identity.

\section{Relaxation towards the stationary correlations}
\label{app:relaxation}
In this Appendix we derive Eq.~\eqref{eq:eta_timecorr}, which describes the approach to the stationary state of the correlator of the slow field $\eta_x(t)$, at distant points $\rho=\norm{x-x'}\gg 1$.
To this end, we first note that the exact difference-field correlation obtained above in Eq.~\eqref{eq:relative-diff} can be written in the form
\begin{equation}
C_{\eta\eta}(\rho,t)
=
2\int_0^t d\tau\,
\left(J-\dot\alpha_\tau\right)
{\cal G}(\rho,t-\tau),
\label{eq:eta-exact-time}
\end{equation}
where ${\cal G}$ is the relative diffusion propagator.  
At large distance and long time, the lattice propagator has the continuum form
\begin{equation}
{\cal G}(\rho,s)
\simeq
\frac{1}{(8\pi Ds)^{d/2}}
\exp\left(-\frac{\rho^2}{8Ds}\right).
\label{eq:relative-propagator}
\end{equation}
To identify the leading approach to stationarity, we separate Eq.~\eqref{eq:eta-exact-time} into
\begin{equation}
C_{\eta\eta}(\rho,t)
=
2J\int_0^t ds\,{\cal G}(\rho,s)
-
2\int_0^t d\tau\,\dot\alpha_\tau
{\cal G}(\rho,t-\tau),
\label{eq:eta-two-pieces}
\end{equation}
where the first term contains the leading slow correction --- indeed, for long times we expect $\dot \alpha_\tau = 0$ (but we will come back to this point below).  The stationary value of this term is
\begin{equation}
C_{\eta\eta}^{\rm ss}(\rho)
=
2J\int_0^\infty ds\,{\cal G}(\rho,s).
\end{equation}
The first integral in \cref{eq:eta-two-pieces} can be evaluated exactly within the continuum asymptotics.  With
$ u=\rho^2/(8Ds)$,
one finds
\begin{equation}
2J\int_0^t ds\,{\cal G}(\rho,s)
=
\frac{J}{4\pi^{d/2}D}\rho^{2-d}
\Gamma\left(\frac d2-1,\frac{\rho^2}{8Dt}\right).
\label{eq:eta_scaling}
\end{equation}
For $Dt\gg\rho^2$, we can use
\begin{equation}
\Gamma(a,z)=\Gamma(a)-\frac{z^a}{a}
+{\mathcal O}(z^{a+1}),
\qquad a=\frac d2-1,
\end{equation}
which gives
\begin{equation}
2J\int_0^t ds\,{\cal G}(\rho,s)
=
C_{\eta\eta}^{\rm ss}(\rho)
-
\frac{4J}{(d-2)(8\pi D)^{d/2}}
t^{-(d-2)/2}
+{\mathcal O}(t^{-d/2}).
\label{eq:missing-tail}
\end{equation}

There remains to estimate the second term in Eq.~\eqref{eq:eta-two-pieces}.  If $\alpha_t$ tends to a finite stationary value, then
\begin{equation}
\int_0^\infty d\tau\,\dot\alpha_\tau
=\alpha_\infty-\alpha_0
\end{equation}
is finite.  For the part of the $\tau$ integral that contains the accumulated change of the density, $t-\tau$ is asymptotically of $\mathcal O(t)$, and therefore (see \cref{eq:relative-propagator})
\begin{equation}
{\cal G}(\rho,t-\tau)\sim t^{-d/2}.
\end{equation}
Consequently,
\begin{equation}
-2\int_0^t d\tau\,\dot\alpha_\tau
{\cal G}(\rho,t-\tau)
={\mathcal O}(t^{-d/2}),
\end{equation}
which is subleading for $d>2$ with respect to the missing-tail contribution $t^{-(d-2)/2}$ in \cref{eq:missing-tail}. The remaining region $\tau\simeq t$, on the other hand, contributes $\simeq 2\dot\alpha_t\int_0^\infty ds\,{\cal G}(\rho,s)=\dot\alpha_t\,C_{\eta\eta}^{\rm ss}(\rho)/J$, which is also subleading provided that $\dot\alpha_t=o(t^{-(d-2)/2})$. For $d=3$ and $d=4$, this is guaranteed as soon as $\alpha_t$ converges and $\dot\alpha_t$ is eventually monotonic, which implies $\dot\alpha_t=o(t^{-1})$; for $d\geq5$, it is consistent with the algebraic approach found in \ref{app:density}. We thus obtain the resulting $C_{\eta\eta}(\rho,t)$ reported in Eq.~\eqref{eq:eta_timecorr}.

Using Eq.~\eqref{eq:leading-G-from-eta}, the leading finite-time particle correlations explicitly read
\begin{align}
&G_{AA}(\rho,t)=G_{BB}(\rho,t)
=
\frac{\Gamma(d/2-1)J}{16\pi^{d/2}D}\rho^{2-d}
-\frac{J}{(d-2)(8\pi D)^{d/2}}
t^{-(d-2)/2}
+{\mathcal O}(t^{-d/2}),\\
&G_{AB}(\rho,t)
=
-\frac{\Gamma(d/2-1)J}{16\pi^{d/2}D}\rho^{2-d}
+\frac{J}{(d-2)(8\pi D)^{d/2}}
t^{-(d-2)/2}
+{\mathcal O}(t^{-d/2}).
\end{align}
In particular, in three dimensions 
the incomplete gamma function reduces to an error function, $\Gamma\left(1/2,z\right)=\sqrt{\pi}\,{\rm erfc}(\sqrt z)$,
hence from \cref{eq:eta_scaling} we actually find 
\begin{equation}
G_{AA}(\rho,t)=G_{BB}(\rho,t)
\simeq
\frac{J}{16\pi D\rho}
\,{\rm erfc}\left(\frac{\rho}{\sqrt{8Dt}}\right),
\end{equation}
and
\begin{equation}
G_{AB}(\rho,t)
\simeq
-\frac{J}{16\pi D\rho}
\,{\rm erfc}\left(\frac{\rho}{\sqrt{8Dt}}\right).
\end{equation}
Expanding ${\rm erfc}(z)=1-2z/\sqrt{\pi}+{\mathcal O}(z^3)$ then yields, for $Dt\gg\rho^2\gg1$, the result reported in Eqs.~\eqref{eq:Gaa-t}--\eqref{eq:Gab-t}.

\section{Relaxation of the single-species density}
\label{app:density}
In this Appendix, we analyze the relaxation to the stationary state of the average single-species density in the instantaneous-reaction limit $K\to\infty$, within the approximation scheme put forward in Section~\ref{sec:density}. To do so, \cref{eq:segregation} instructs us to study $S(t)\equiv \langle\eta_x^2(t)\rangle$, which we do here by continuing the analysis initiated in \ref{app:slow-field}. In this case, we have to address the question of how for $d \geq 3$ the steady-state value $\langle \eta_x(t=\infty) \eta_{x'}(t=\infty) \rangle$ is approached in time for the case $\rho = 0$, i.e.~for the correlation function at coinciding points $x$ and $x'$. This issue is a priori non-trivial, since the small-$\lambda$ expansion of the lattice propagator at coinciding points differs depending on whether the random walk is only transient ($2<d\le4$) or strongly transient ($d>4$). As we show below, however, the leading long-time correction takes the same form for all $d>2$.

At coinciding points $x=x'$, the Laplace-domain expression~\eqref{b} can be represented in terms of special functions using the results of Joyce~\cite{Joyce1972,Joyce1973}. In the steady state, the equal-point correlation is
\begin{equation}
    \langle \eta_x(t=\infty) \eta_{x}(t=\infty) \rangle = 2 J\, G_{\lambda=0}(\{0\}|\{0\}) ,
    \label{eq:equal-point}
\end{equation}
where the latter is the (Laplace-transformed) propagator for a lattice random walk, some properties of which were recalled in \ref{app:slow-field}. 
In particular, one can express~\cite{Joyce1972,Joyce1973}
\begin{equation}
G_{\lambda=0}(\{0\}|\{0\}) = \frac{W_d}{4 d D},
\end{equation}
in terms of the Watson integral introduced in \cref{eq:nss},
which is convergent for $d>2$. From \cref{eq:equal-point}, for $d>2$, the exact stationary variance of the slow field is then
\begin{equation}
S_\infty=2J G_{\lambda=0}(\{0\}|\{0\})=\frac{JW_d}{2dD},
\label{eq:Sinf}
\end{equation}
which justifies the result reported in \cref{eq:nss}.

To obtain the temporal correction, we set $x'=x$ in the exact lattice expression~\eqref{ee}, which takes the form of \cref{eq:eta-exact-time} with $\rho=0$ and ${\cal G}(0,s)=\mathrm e^{-4dDs}I_0^d(4Ds)$. Subtracting it from its stationary value $S_\infty=2J\int_0^\infty ds\,{\cal G}(0,s)$ gives
\begin{equation}
S_\infty-S(t)
=
2J\int_t^\infty ds\,{\cal G}(0,s)
+
2\int_0^t d\tau\,\dot\alpha_\tau\,{\cal G}(0,t-\tau).
\label{eq:S-decomposition}
\end{equation}
By the same argument as in \ref{app:relaxation}, the contribution to the second term from $t-\tau={\mathcal O}(t)$ is of ${\mathcal O}(t^{-d/2})$, while the region $\tau\simeq t$, where ${\cal G}(0,t-\tau)={\mathcal O}(1)$, contributes $\simeq 2\dot\alpha_t\,G_{\lambda=0}(\{0\}|\{0\})$. The latter is subleading provided that $\dot\alpha_t=o(t^{-(d-2)/2})$. We assume this to be the case, and check a posteriori that this assumption is self-consistent: the resulting \cref{eq:ntime} indeed gives $\dot\alpha_t\sim t^{-d/2}$. Conversely, assuming $\dot\alpha_t\sim t^{-\gamma}$ with $\gamma\le(d-2)/2$ would lead to $\alpha_t-\alpha_\infty\sim t^{-\gamma}$, and thus to $\dot\alpha_t\sim t^{-\gamma-1}$, which is a contradiction.

We now turn to the first term on the right-hand side of \cref{eq:S-decomposition}: since only long times $s\geq t$ contribute to it, we can use the long-time form of the relative diffusion propagator, Eq.~\eqref{eq:relative-propagator}, to obtain
\begin{equation}
2J\int_t^\infty ds\,{\cal G}(0,s)
\simeq
2J\int_t^\infty ds\,(8\pi Ds)^{-d/2}=
\frac{4J}{(d-2)(8\pi D)^{d/2}}
t^{-(d-2)/2},
\end{equation}
hence
\begin{equation}
S(t)=S_\infty-
\frac{4J}{(d-2)(8\pi D)^{d/2}}t^{-(d-2)/2}
+o\left(t^{-(d-2)/2}\right).
\label{eq:S-time}
\end{equation}
Now we write $S(t)=S_\infty-\Delta S(t)$ and expand the square root in Eq.~\eqref{eq:segregation}, which gives
\begin{align}
\alpha_t
\simeq \sqrt{\frac{S_\infty-\Delta S(t)}{2\pi}}
=\alpha_\infty
\left(1-\frac{\Delta S(t)}{S_\infty}\right)^{1/2}=\alpha_\infty\left[
1-\frac{\Delta S(t)}{2S_\infty}
+\mathcal O\left(\Delta S^2\right)
\right].
\label{26112026_1420}
\end{align}
Using \cref{eq:Sinf,eq:S-time}, one then obtains \cref{eq:ntime}. In particular, in $d=3$, one finds $W_3\simeq1.516386$, and thus (using the expression~\eqref{eq:nss} for $\alpha_\infty$)
\begin{equation}
\alpha_t\simeq
0.20056\sqrt{\frac JD}
\left[1-\frac{0.0628}{\sqrt{Dt}}+o(t^{-1/2})\right].
\end{equation}

\section*{References}

\bibliographystyle{iopart-num}
\bibliography{biblio} 

\providecommand{\newblock}{}
\begin{thebibliography}{10}
\expandafter\ifx\csname url\endcsname\relax
  \def\url#1{{\tt #1}}\fi
\expandafter\ifx\csname urlprefix\endcsname\relax\def\urlprefix{URL }\fi
\providecommand{\eprint}[2][]{\url{#2}}

\bibitem{Doi1976a}
Doi M 1976 {\em J. Phys. A: Math. Gen.\/} {\bf 9} 1465--1477

\bibitem{Doi1976b}
Doi M 1976 {\em J. Phys. A: Math. Gen.\/} {\bf 9} 1479--1495

\bibitem{Peliti1985}
Peliti L 1985 {\em J. Physique\/} {\bf 46} 1469--1483

\bibitem{TauberHowardVollmayrLee2005}
T\"auber U~C, Howard M and Vollmayr-Lee B~P 2005 {\em J. Phys. A: Math. Gen.\/} {\bf 38} R79--R131

\bibitem{GardinerChaturvedi1977}
Gardiner C~W and Chaturvedi S 1977 {\em J. Stat. Phys.\/} {\bf 17} 429--468

\bibitem{ChaturvediGardiner1978}
Chaturvedi S and Gardiner C~W 1978 {\em J. Stat. Phys.\/} {\bf 18} 501--522

\bibitem{ChaturvediGardinerWalls1976}
Chaturvedi S, Gardiner C~W and Walls D~F 1976 {\em Phys. Lett. A\/} {\bf 57} 404--406

\bibitem{Oshanin2004}
Oshanin G, Popescu M~N and Dietrich S 2004 {\em Phys. Rev. Lett.\/} {\bf 93}(2) 020602

\bibitem{OvchinnikovBurlatskii1986}
Ovchinnikov A~A and Burlatskii S~F 1986 {\em JETP Lett.\/} {\bf 43} 638--641 {Russian} original: Pis'ma Zh. Eksp. Teor. Fiz. 43, 494 (1986)

\bibitem{AnackerKopelman1987}
Anacker L~W and Kopelman R 1987 {\em Phys. Rev. Lett.\/} {\bf 58} 289--291

\bibitem{LindenbergWestKopelman1988}
Lindenberg K, West B~J and Kopelman R 1988 {\em Phys. Rev. Lett.\/} {\bf 60} 1777--1780

\bibitem{ArgyrakisBurlatskyClementOshanin2001}
Argyrakis P, Burlatsky S~F, Cl{\'e}ment E and Oshanin G 2001 {\em Phys. Rev. E\/} {\bf 63} 021110

\bibitem{ReyCardy1999}
Rey P~A and Cardy J 1999 {\em J. Phys. A: Math. Gen.\/} {\bf 32} 1585--1603

\bibitem{ZeldovichOvchinnikov1977}
Zel'dovich Y~B and Ovchinnikov A~A 1977 {\em JETP Lett.\/} {\bf 26} 440--442

\bibitem{ZeldovichOvchinnikov1978}
Zel'dovich Y~B and Ovchinnikov A~A 1978 {\em Sov. Phys. JETP\/} {\bf 47} 829--834 zh. Eksp. Teor. Fiz. 74, 1588--1598 (1978)

\bibitem{OshaninBurlatsky1989}
Oshanin G~S and Burlatsky S~F 1989 {\em J. Phys. A: Math. Gen.\/} {\bf 22} L973--L976

\bibitem{GopichSzabo2002}
Gopich I~V and Szabo A 2002 {\em Chem. Phys.\/} {\bf 284} 91--102

\bibitem{Voituriez-2005}
Voituriez R, Moreau M and Oshanin G 2005 {\em J. Chem. Phys.\/} {\bf 122} 084103 ISSN 0021-9606

\bibitem{Droz1994}
Droz M and McKane A 1994 {\em J. Phys. A: Math. Gen.\/} {\bf 27} L467--L474 ISSN 1361-6447

\bibitem{Benitez2016}
Benitez F, Duclut C, Chat{\'e} H, Delamotte B, Dornic I and Mu{\~n}oz M~A 2016 {\em Phys. Rev. Lett.\/} {\bf 117} 100601

\bibitem{Benderskii1976}
Benderskii V~A, Brikenshtein V~K, Kozhushner M~A, Kuznetsova I~A and Filippov P~G 1976 {\em Sov. Phys. JETP\/} {\bf 43} 268--273

\bibitem{Benderskii1981}
Benderskii V~A, Brikenshtein V~K, Filippov P~G and Shamovskii I~A 1981 {\em Phys. Status Solidi B\/} {\bf 106} 407--418

\bibitem{Oshanin1994}
Oshanin G, Burlatsky S~F, Cl{\'e}ment E, Graff D~S and Sander L~M 1994 {\em J. Phys. Chem.\/} {\bf 98} 7390--7394

\bibitem{Gardiner2009}
Gardiner C~W 2009 {\em Stochastic Methods: A Handbook for the Natural and Social Sciences\/} 4th ed ({\em Springer Series in Synergetics\/} vol~13) (Berlin, Heidelberg: Springer) ISBN 978-3-540-70712-7

\bibitem{EdwardsWilkinson1982}
Edwards S~F and Wilkinson D~R 1982 {\em Proc. R. Soc. Lond. A\/} {\bf 381} 17--31

\bibitem{BarabasiStanley1995}
Barab{\'a}si A~L and Stanley H~E 1995 {\em Fractal Concepts in Surface Growth\/} (Cambridge: Cambridge University Press)

\bibitem{Krug1997}
Krug J 1997 {\em Adv. Phys.\/} {\bf 46} 139--282

\bibitem{Montroll1965}
Montroll E~W and Weiss G~H 1965 {\em J. Math. Phys.\/} {\bf 6} 167--181

\bibitem{Venturelli_2022}
Venturelli D, Ferraro F and Gambassi A 2022 {\em Phys. Rev. E\/} {\bf 105}(5) 054125

\bibitem{venturelli2025}
Venturelli D, Illien P, Grabsch A and B{\'e}nichou O 2025 {\em Phys. Rev. Lett.\/} {\bf 135}(12) 127101

\bibitem{table}
Gradshteyn I~S and Ryzhik I~M 2007 {\em Table of integrals, series, and products\/} 7th ed (Elsevier/Academic Press, Amsterdam)

\bibitem{Joyce1972}
Joyce G~S 1972 {\em J. Phys. A\/} {\bf 5} L65--L68

\bibitem{Joyce1973}
Joyce G~S 1973 {\em Phil. Trans. Royal Soc. London A\/} {\bf 273} 583--610

\end{thebibliography}

\end{document}